\documentclass[a4paper,11pt]{article}
\usepackage{pos}
\usepackage{wrapfig}
\usepackage{microtype}

\newcommand{\qhat}{\hat{q}}
\newcommand{\sNN}{\sqrt{s_{\mathrm{NN}}}}
\newcommand{\Tc}{T_{\mathrm{c}}}
\newcommand{\matter}{\texttt{MATTER}}
\newcommand{\lbt}{\texttt{LBT}}
\newcommand{\jetscape}{\textsc{Jetscape}}
\newcommand{\pT}{p_{\mathrm{T}}}
\newcommand{\RAA}{R_{\mathrm{AA}}}

\title{Effect of hadronic matter on parton energy loss}
\ShortTitle{Effect of hadronic matter on parton energy loss}

\author*[a]{Ritoban Datta}
\author[a]{Abhijit Majumder}

\affiliation[a]{Department of Physics and Astronomy, Wayne State University,\\
  Detroit, MI 48201, USA}

\emailAdd{ritoban@wayne.edu}
\emailAdd{majumder@wayne.edu}

\abstract{
Should parton energy loss stop at the QCD transition? A hard parton that is still sufficiently virtual when it
leaves the quark--gluon plasma can continue to scatter from the partonic constituents of the hot hadron resonance
gas. Lattice QCD suggests that $\qhat/T^3$ decreases as $T$ approaches $\Tc$, whereas the hard-thermal-loop
(HTL) estimate grows as the temperature drops. We therefore modify the thermal distribution of scattering centers
in the \matter{} and \lbt{} kernels of the \jetscape{} framework, so that $\qhat/T^3$ decreases near and below $\Tc$.
This allows us to extend partonic energy loss into the hadronic phase. Hadronic matter also acts at the other
end of the collision: before the plasma forms, hard production is modified by shadowing in the cold nuclei. We
include shadowing through nuclear parton distribution functions. We present $\RAA$ and high-$\pT$ $v_2$ of
charged hadrons and jets, and the groomed jet radius $r_g$, in central to semi-peripheral Pb--Pb collisions at
$\sNN = 5.02$~TeV.
}

\FullConference{13th International Conference on Hard and Electromagnetic Probes of High-Energy Nuclear Collisions (HardProbes2026)\\
21-26 June 2026\\
Nashville, Tennessee, USA\\}

\begin{document}
\maketitle

\section{Motivation and setup}
\label{sec:setup}

Multistage simulations in the \jetscape{} framework~\cite{JETSCAPE:2019udz}, combining a high-virtuality
\matter{} stage~\cite{Majumder:2013re,Cao:2017qpx} with a low-virtuality \lbt{} stage~\cite{He:2015pra,Cao:2016gvr}
and a consistent treatment of scattering and recoil, address jet and leading-hadron $\RAA$ over a range of
centralities (0--50\%), from top RHIC to LHC energies~\cite{JETSCAPE:2022jer}. However, slight tensions
appear when jets and leading hadrons are compared with data simultaneously, mostly for hadrons with
$\pT < 30$~GeV~\cite{JETSCAPE:2024cqe}. In addition, the description of $\RAA$ deteriorates
gradually above 50\% centrality, and the calculated high-$\pT$ $v_2$ has typically been lower than measured for
both leading hadrons and jets~\cite{Park:2019sdn,JETSCAPE:2020hue}.

\begin{wrapfigure}{r}{0.40\textwidth}
  \vspace{-0.8\baselineskip}
  \centering
  \includegraphics[width=0.385\textwidth]{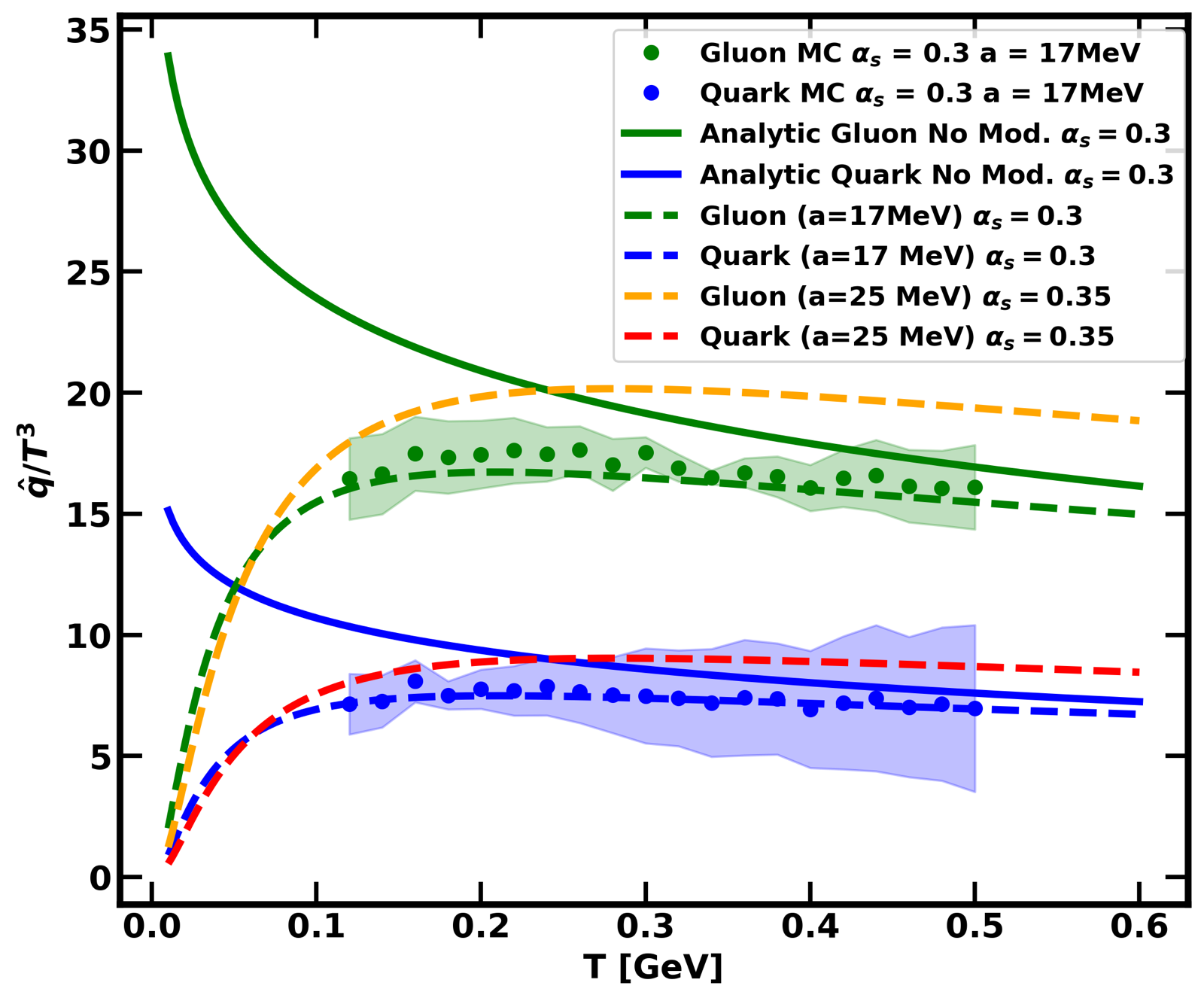}
  \caption{$\qhat/T^3$ for gluons (upper) and quarks (lower curves): HTL limits with constant $\alpha_s = 0.3$
    (solid); reduced distributions with $n = 1$ (dashed) for $a = 17$~MeV, $\alpha_s = 0.3$ and for
    $a = 25$~MeV, $\alpha_s = 0.35$; single-scattering Monte Carlo in a static medium for $a = 17$~MeV
    (symbols, bands).}
  \label{fig:qhat}
  \vspace{-0.8\baselineskip}
\end{wrapfigure}
These issues motivate a closer look at how energy loss is treated as the medium cools through the transition.
With Fermi--Dirac and Bose--Einstein distributions for the medium partons, the leading-order perturbative
estimate of $\qhat/T^3$, with HTL Debye screening~\cite{Braaten:1989mz,Frenkel:1989br}, gradually increases
with decreasing temperature until it is no longer valid in the vicinity of the phase transition (solid curves in
Fig.~\ref{fig:qhat}), and energy loss is terminated near $\Tc \simeq 160$~MeV~\cite{JETSCAPE:2022jer}. Lattice
QCD instead suggests a shallow maximum of $\qhat/T^3$, followed by a decrease as the temperature is
lowered~\cite{Kumar:2020wvb}. Since a crossover offers no reason for $\qhat$ to vanish discontinuously, a parton
that is still sufficiently virtual when it crosses the Cooper--Frye surface can continue to interact with the
partonic constituents of the thermally excited hadron resonance gas. These late-stage interactions are particularly relevant in peripheral collisions, where the QGP
phase is shorter lived and the system spends a larger fraction of its evolution in the hadronic phase.

Modeling these interactions requires a $\qhat$ that decreases smoothly through the transition. To reproduce
this behavior, we modify the medium recoil distribution of quarks and gluons as
\begin{equation}
  n_R(E,T) = \frac{d_s\, d_N}{\exp\!\left[E\,F(T)/T\right] \pm 1}\,, \qquad
  F(T) = 1 + \sum_{n=1}^{N} \left(\frac{a_n}{T}\right)^{\!n},
  \label{eq:nR}
\end{equation}
where $d_s$ and $d_N$ are the spin and color degeneracies. The modification may be viewed as a rescaling of the
quasiparticle energy, $E \to E\,F(T)$, as a reduced effective temperature, $T/F(T)$, or through a fugacity-like
factor, $z_{\mathrm{eff}} = \exp[-E\,(F-1)/T] < 1$, corresponding to a depletion of thermally active
color-carrying quasiparticles. The correction falls off as inverse powers of $T$, so at high temperature the standard
distributions are recovered.

In this work, the expansion is truncated to a single term, $F(T) = 1 + (a/T)^n$, and the modification is
introduced systematically in both the scattering and radiative kernels of \matter{} and \lbt{}~\cite{jetmod}. In the small-angle approximation, the modified distribution gives $m_D^2 \to m_D^2/F^2$,
$\Gamma \to \Gamma/F$ and $\qhat \propto F^{-3}$ up to a logarithm~\cite{Datta:2025hmp}. As a result,
$\qhat/T^3$ turns over as the temperature decreases (dashed curves in Fig.~\ref{fig:qhat}), in qualitative
agreement with the lattice trend.

We apply the modified kernels in simulations of Pb--Pb collisions at $\sNN = 5.02$~TeV that also include
initial-state nuclear effects from EPS09~\cite{Eskola:2009uj}. The medium is obtained from \textsc{TRENTo}
initial conditions~\cite{Moreland:2014oya}, free streaming~\cite{Liu:2015nwa} and (2+1)D viscous hydrodynamics
with \texttt{MUSIC}~\cite{Schenke:2010nt,Paquet:2015lta}, following the \jetscape{} v3.5 AA22 tune. Hard
partons are generated with \textsc{Pythia}\,8~\cite{Sjostrand:2007gs} using NNPDF2.3 free-proton
PDFs~\cite{NNPDF:2012ball}, evolve in \matter{} above the virtuality $Q_{\mathrm{sw}} = 2$~GeV and in \lbt{}
below it, and are hadronized with colorless Lund strings. We take $n = 1$ for simplicity; it was not fitted to RHIC or LHC data. The results shown here use $n = 1$ and $a = 25$~MeV, with the in-medium coupling
$\alpha_s^{\mathrm{fix}}$ (the value of the running coupling at $Q = 1$~GeV) raised from $0.3$ to $0.45$. The
larger coupling compensates both for the lower $\qhat$ from the modified distribution and for shadowing. All other hard-sector parameters are kept at the values of Ref.~\cite{JETSCAPE:2022jer}.

Including nuclear PDFs also affects the normalization of $\RAA$. Converting the simulated cross sections into
per-event yields requires an effective inelastic nucleon--nucleon cross section for collisions inside a nucleus,
which can differ from the one measured in $pp$ collisions. We parametrize this difference by a factor
$\lambda$, with $\RAA \simeq \lambda\, d\sigma_{AA}/d\sigma_{pp}$. Since final-state energy loss is small in
$p$--Pb, $\sqrt{\lambda}$ (the contribution of one nucleus) is fixed by fitting our $p$--Pb calculation to the
measured hadron~\cite{CMS:2016xef} and jet~\cite{ATLAS:2014cpa} $R_{p\mathrm{Pb}}$ at $5.02$~TeV
simultaneously. The fit gives
$\sqrt{\lambda} \simeq 1.1 \pm 5\%$, where the range is the spread between the hadron and jet data. The bands
in Fig.~\ref{fig:RAA} include this uncertainty.

\section{Results and discussion}
\label{sec:results}

\begin{figure}[p]
  \centering
  \includegraphics[width=0.305\textwidth]{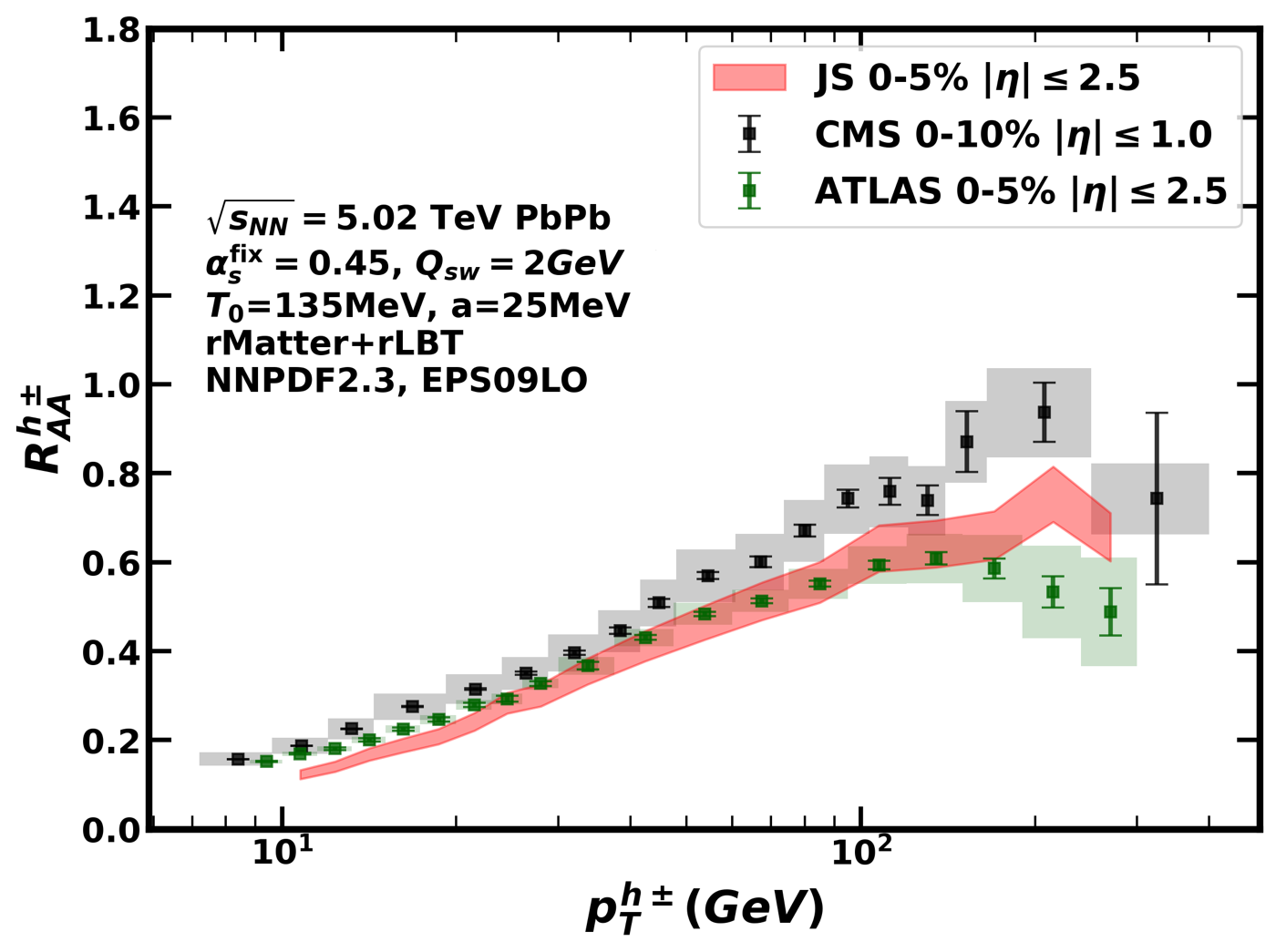}\hfill
  \includegraphics[width=0.305\textwidth]{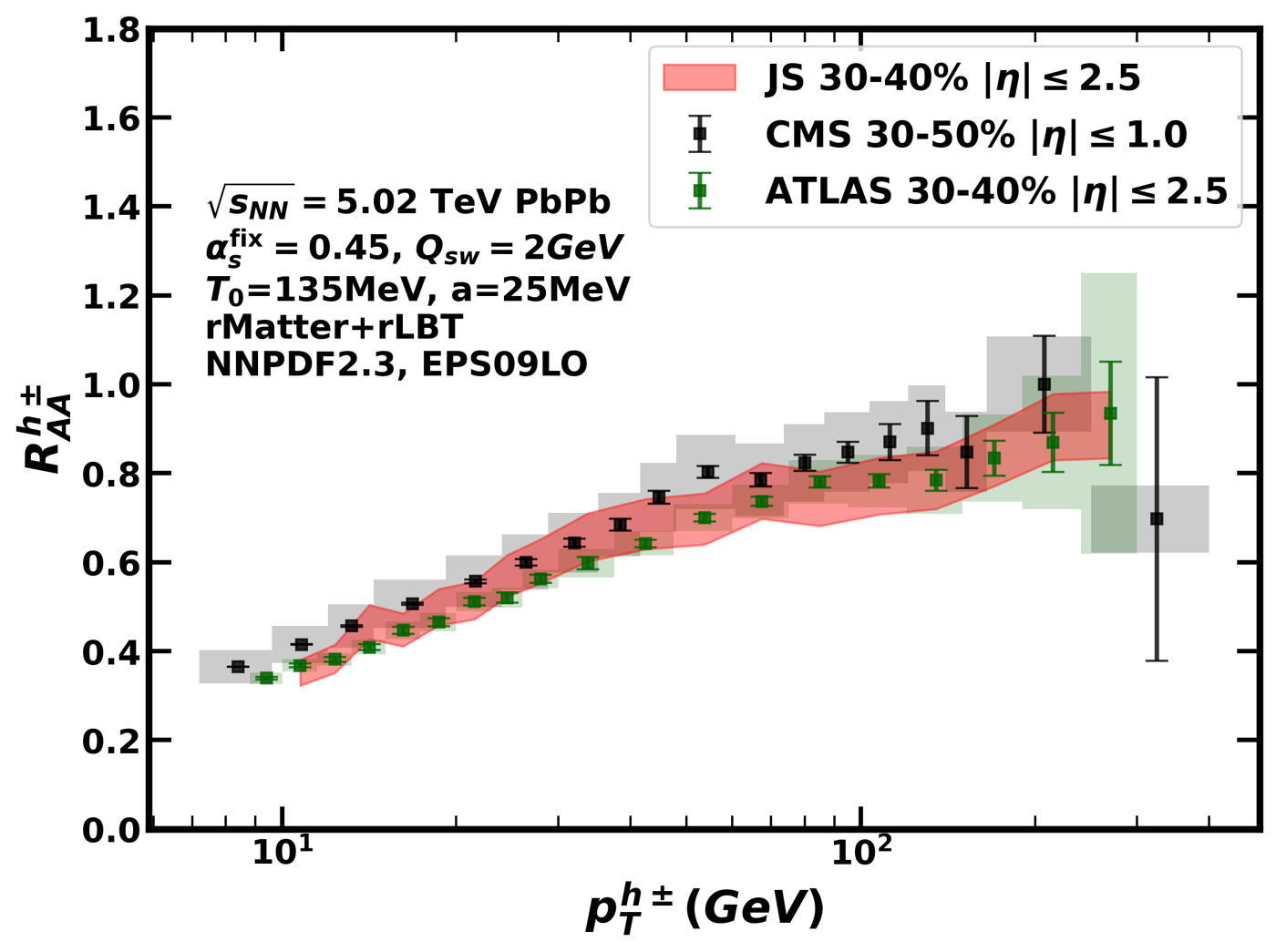}\hfill
  \includegraphics[width=0.305\textwidth]{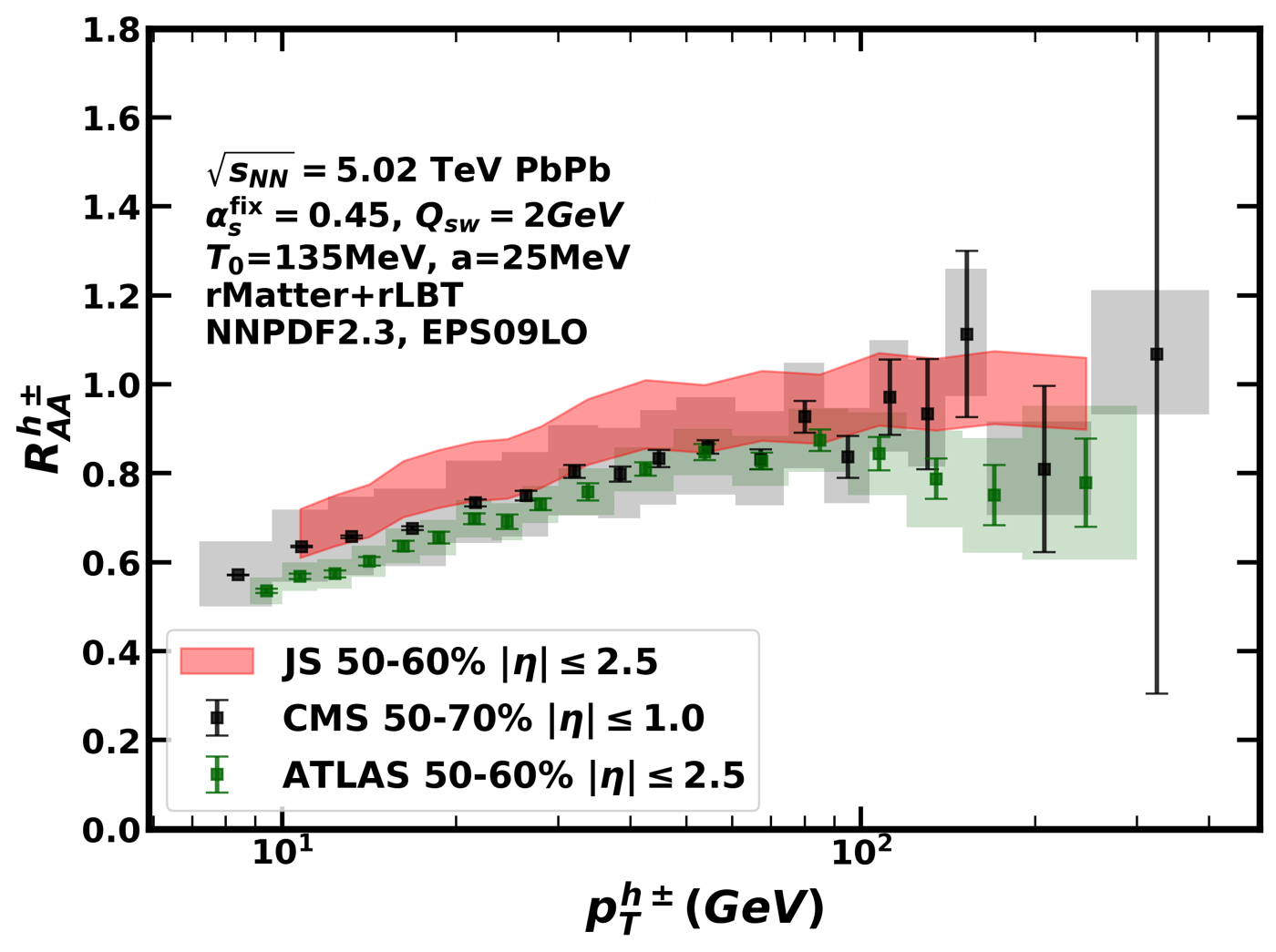}\\[2pt]
  \includegraphics[width=0.305\textwidth]{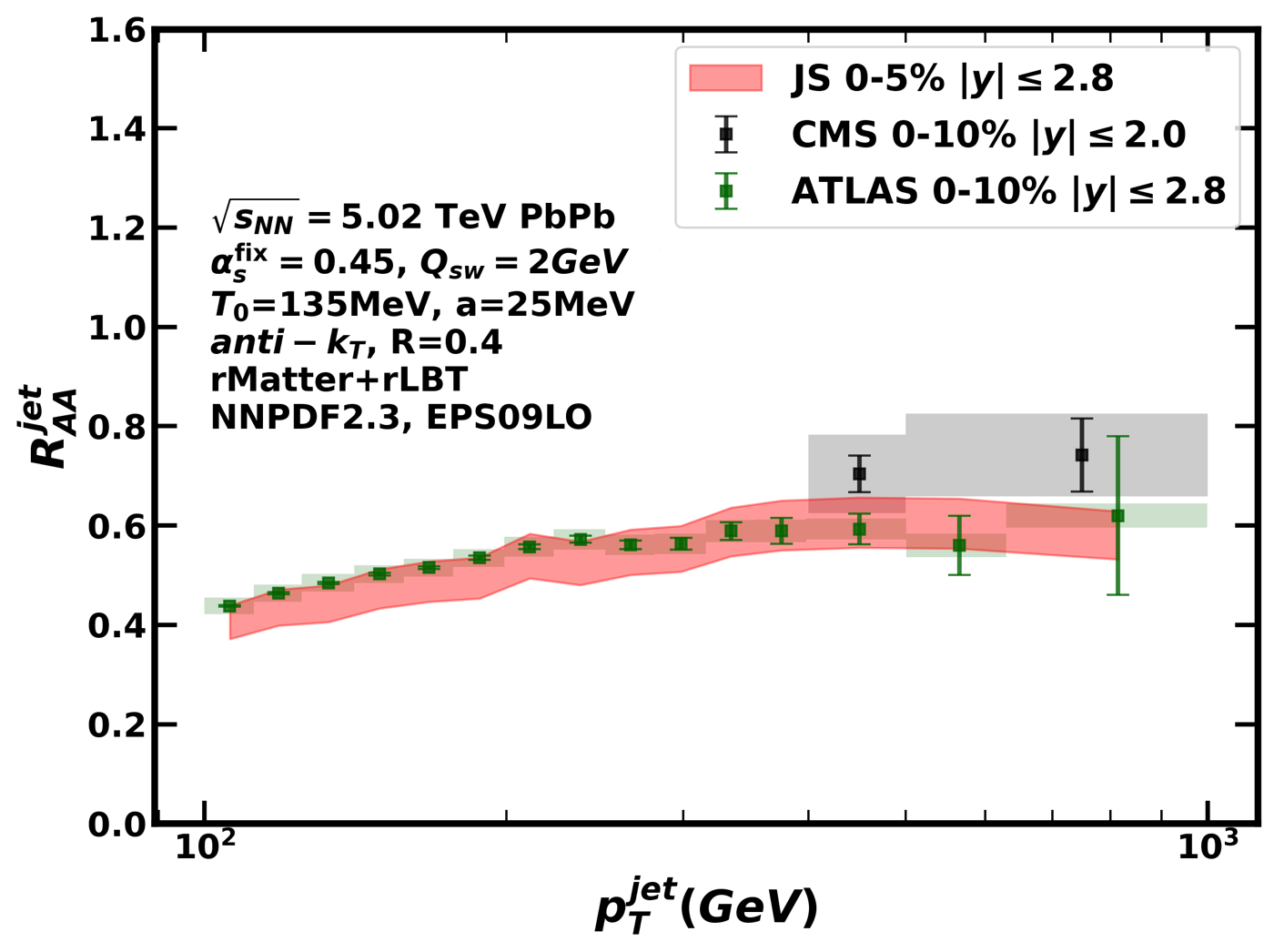}\hfill
  \includegraphics[width=0.305\textwidth]{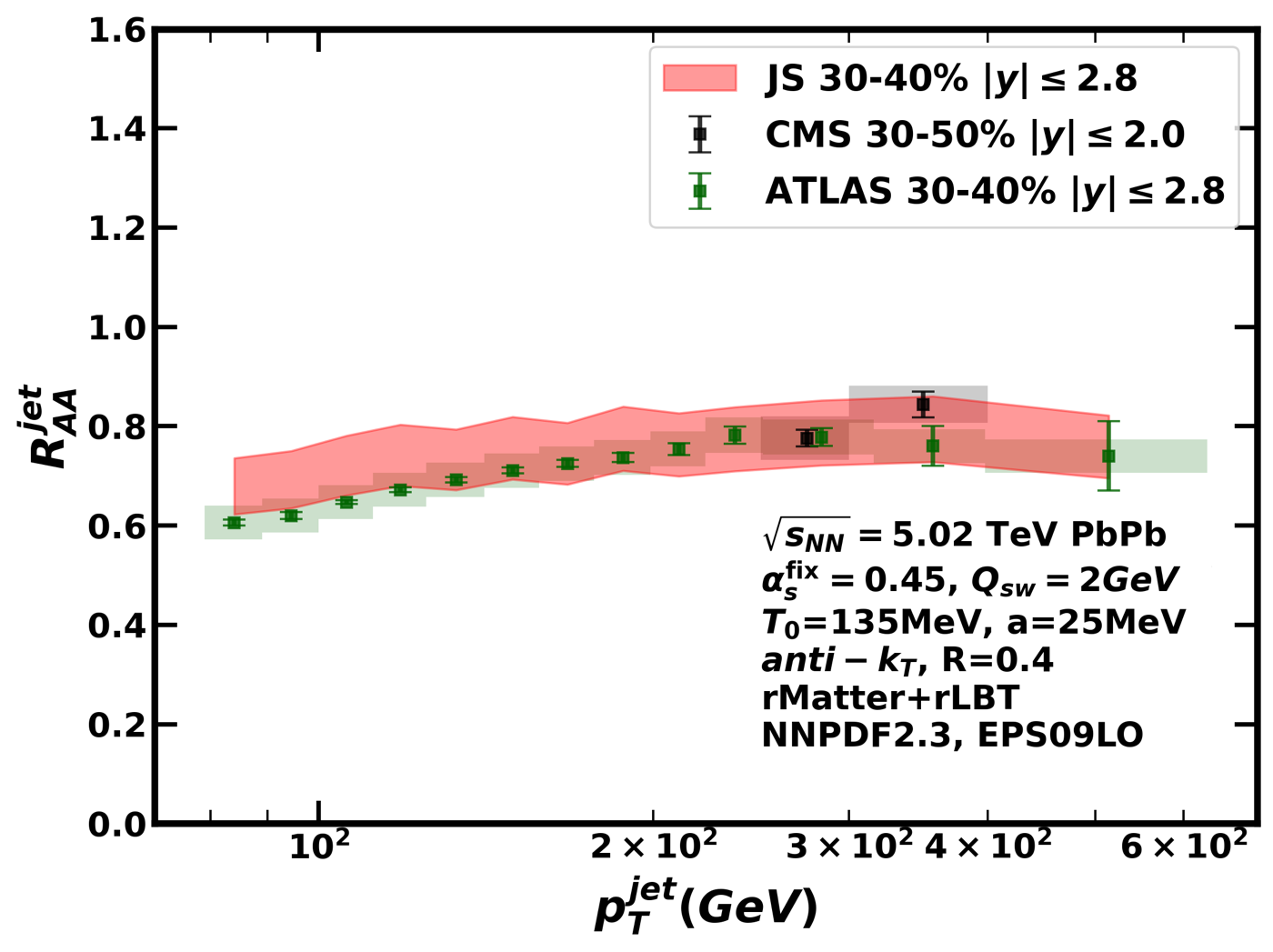}\hfill
  \includegraphics[width=0.305\textwidth]{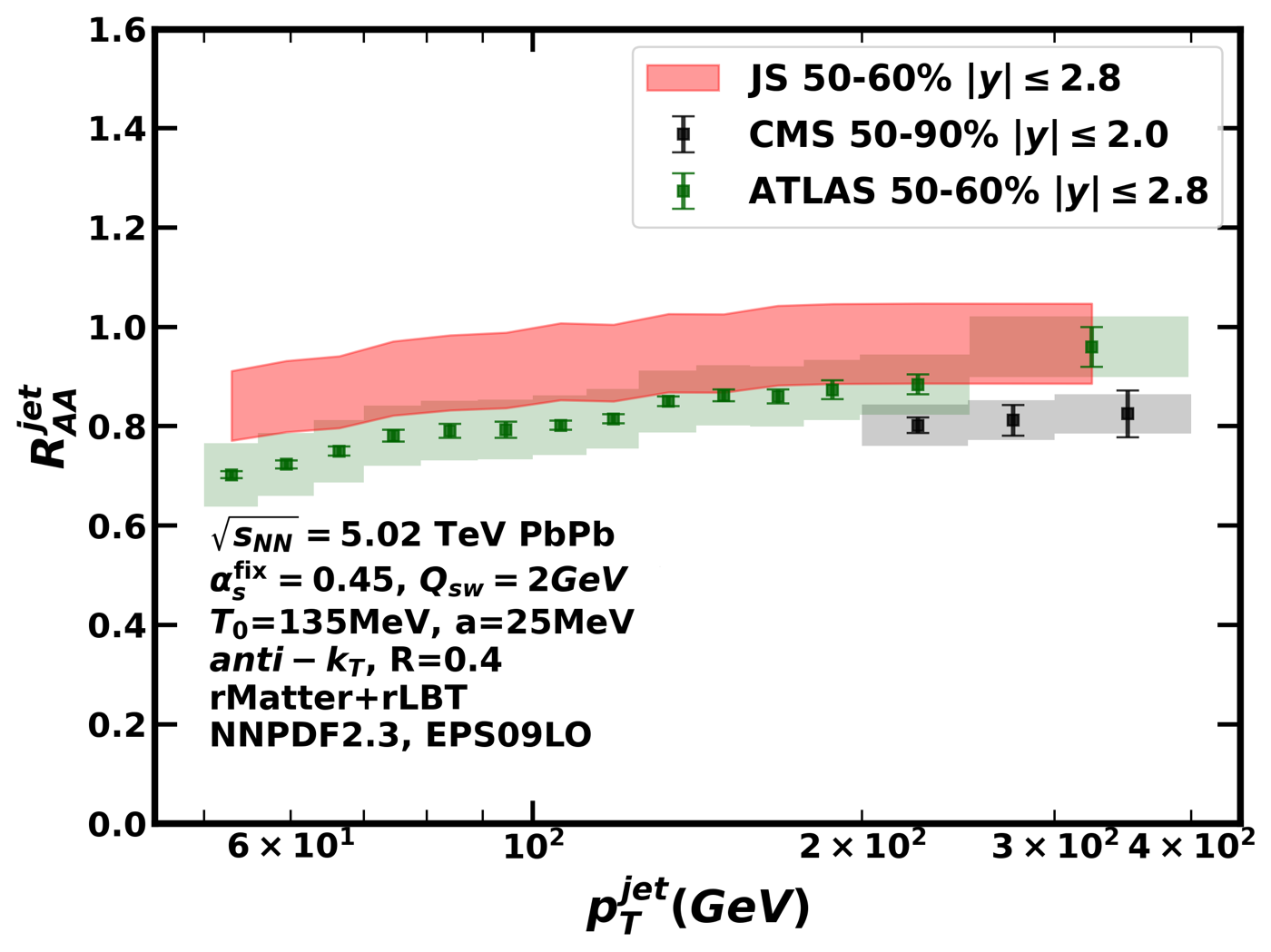}
  \caption{$\RAA$ of charged hadrons (top) and $R = 0.4$ jets (bottom) in 5.02~TeV Pb--Pb collisions, 0--5\%,
    30--40\% and 50--60\% (left to right): model (bands, including the $\lambda$ uncertainty) versus
    ATLAS~\cite{ATLAS:2022kqu,ATLAS:2018gwx} and CMS~\cite{CMS:2016xef,CMS:2021vui} data.}
  \label{fig:RAA}
  \vspace{0.3\baselineskip}
  \includegraphics[width=0.305\textwidth]{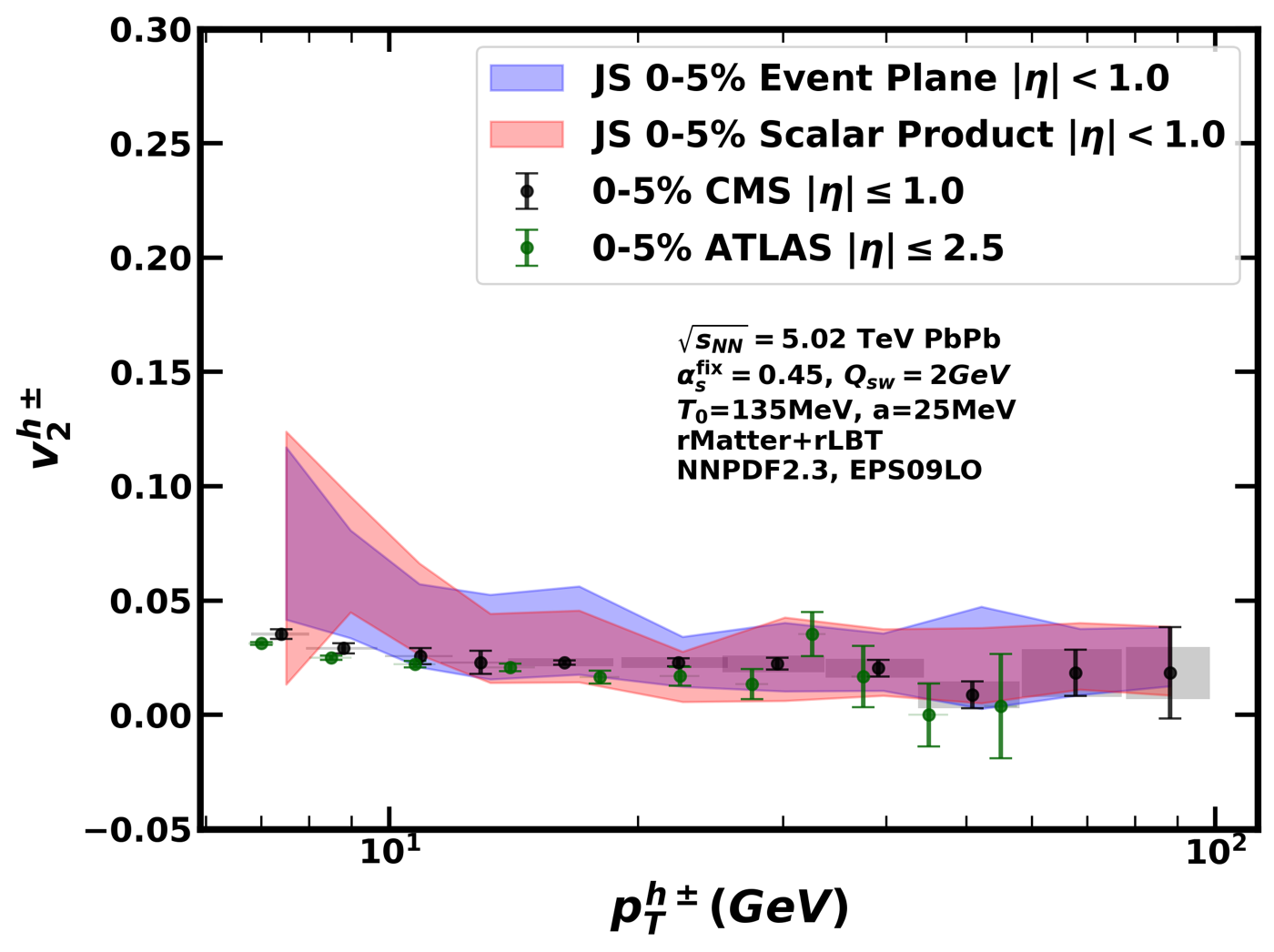}\hfill
  \includegraphics[width=0.305\textwidth]{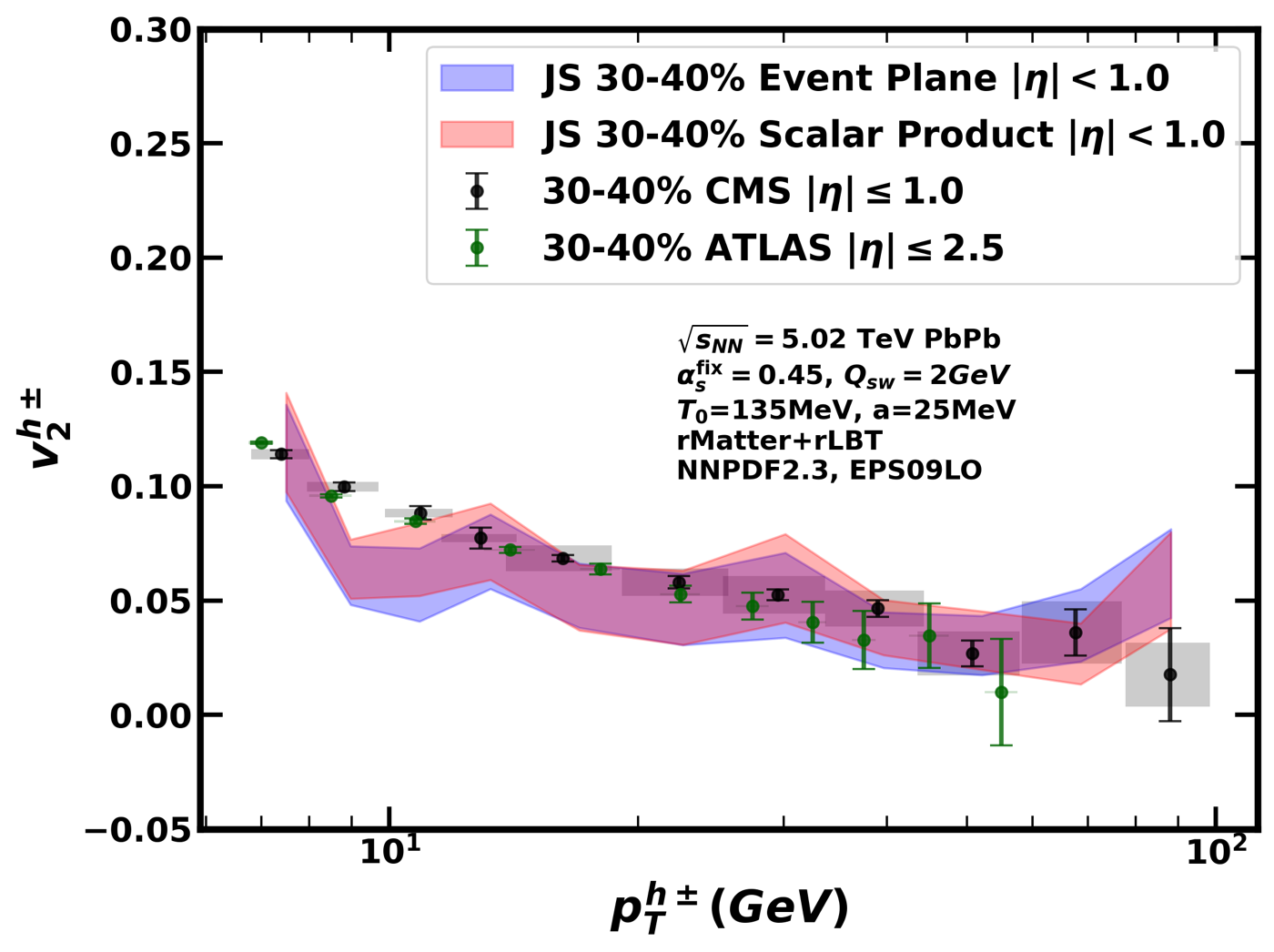}\hfill
  \includegraphics[width=0.305\textwidth]{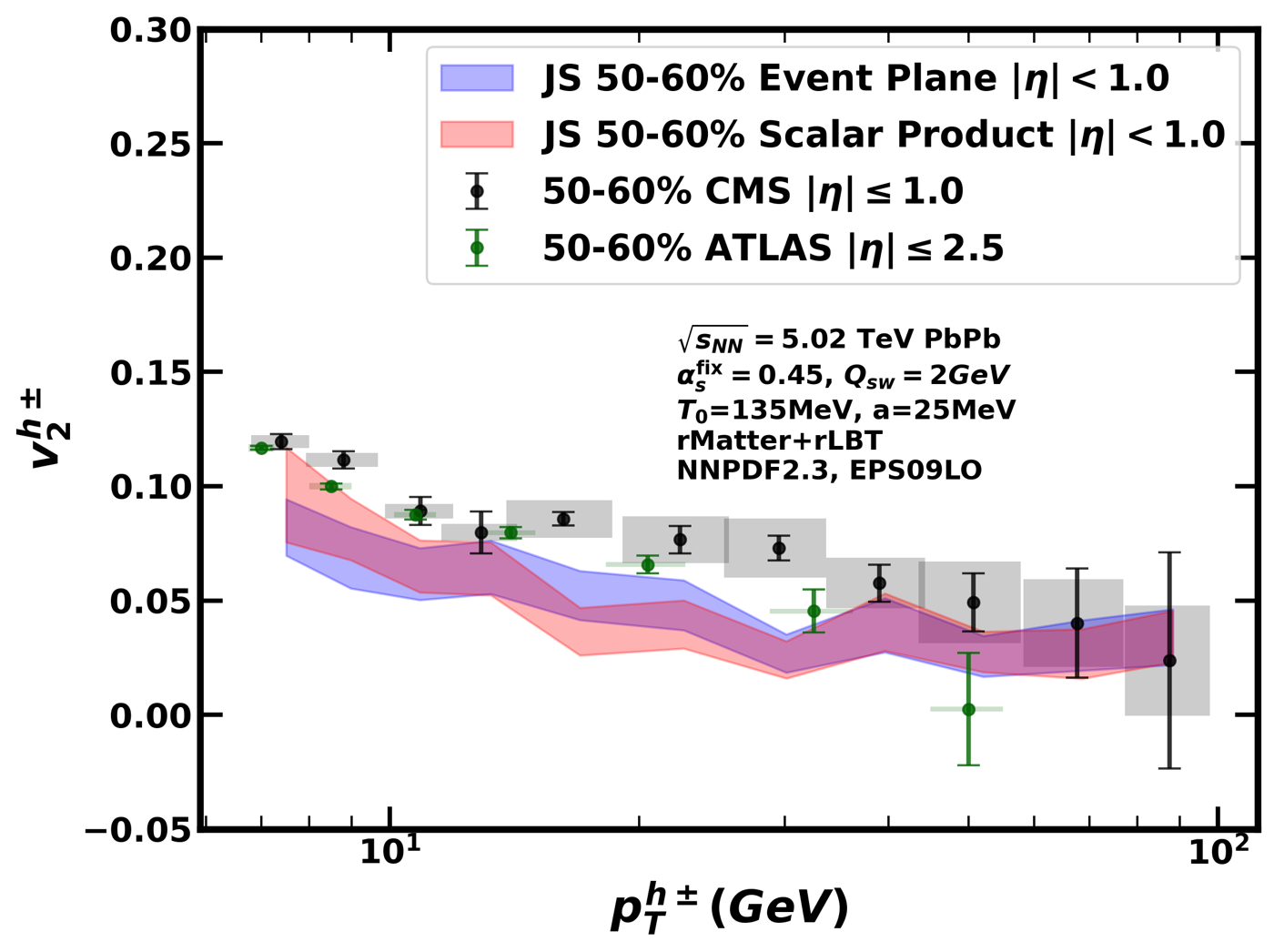}\\[2pt]
  \includegraphics[width=0.305\textwidth]{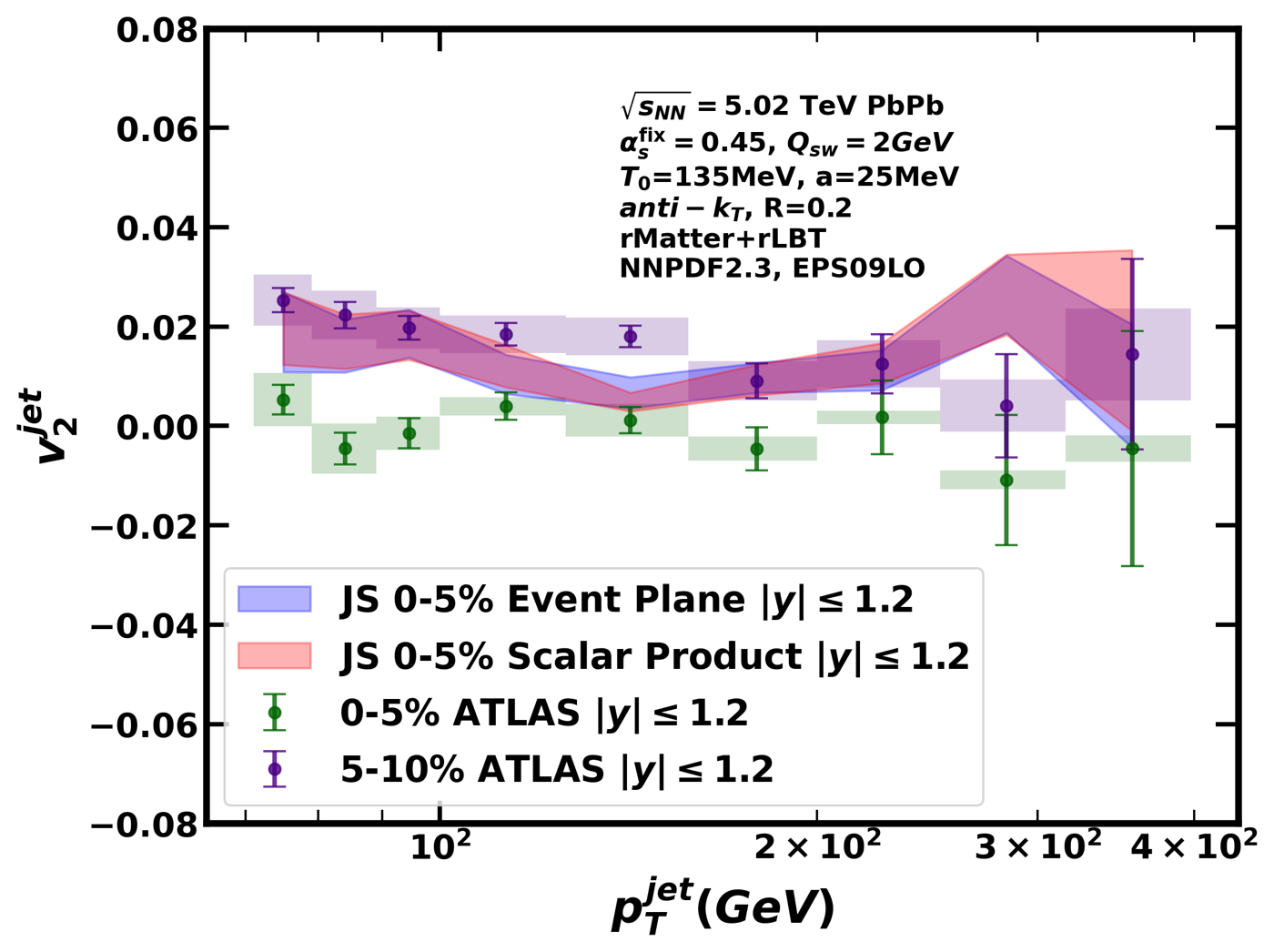}\hfill
  \includegraphics[width=0.305\textwidth]{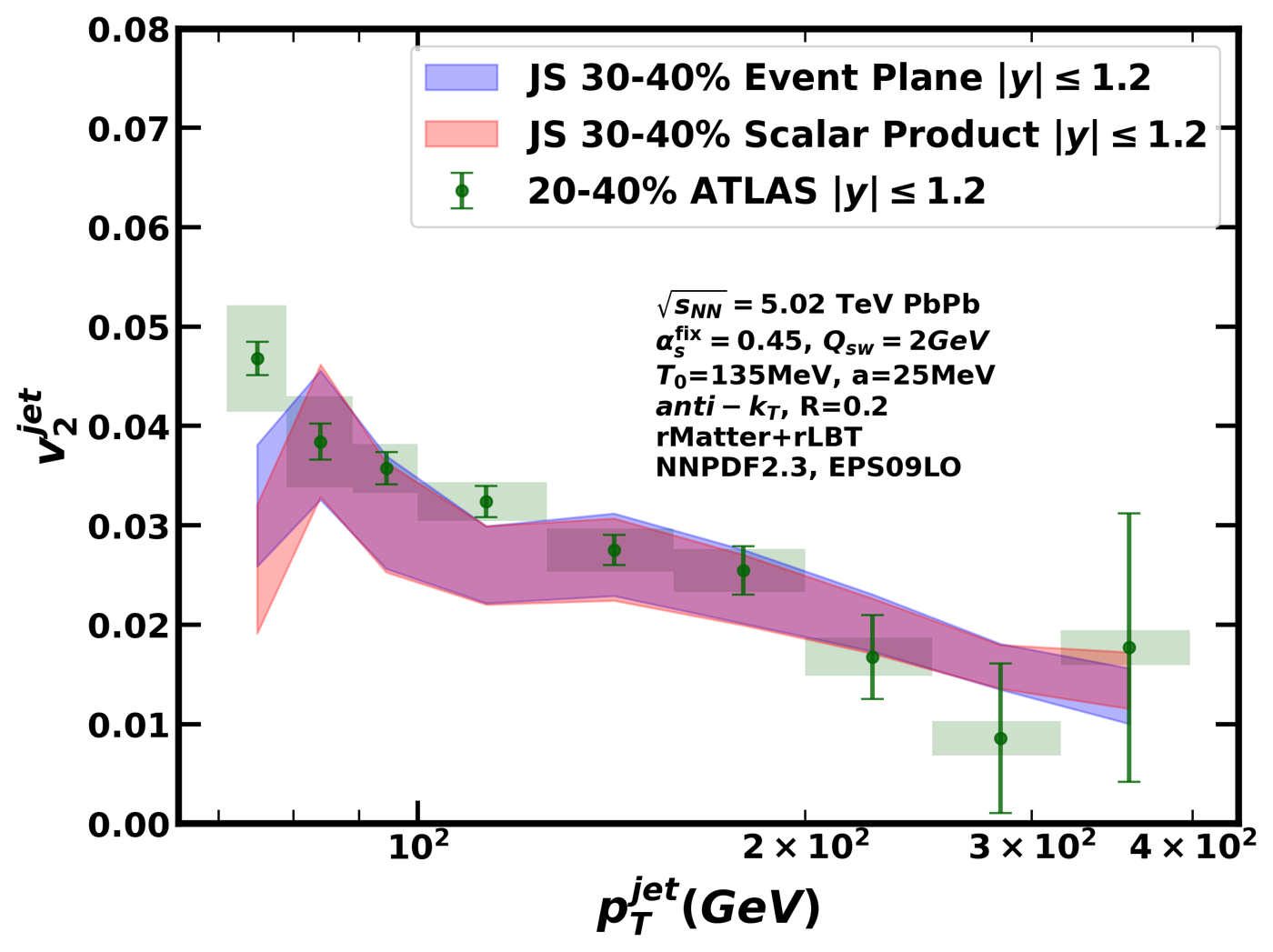}\hfill
  \includegraphics[width=0.305\textwidth]{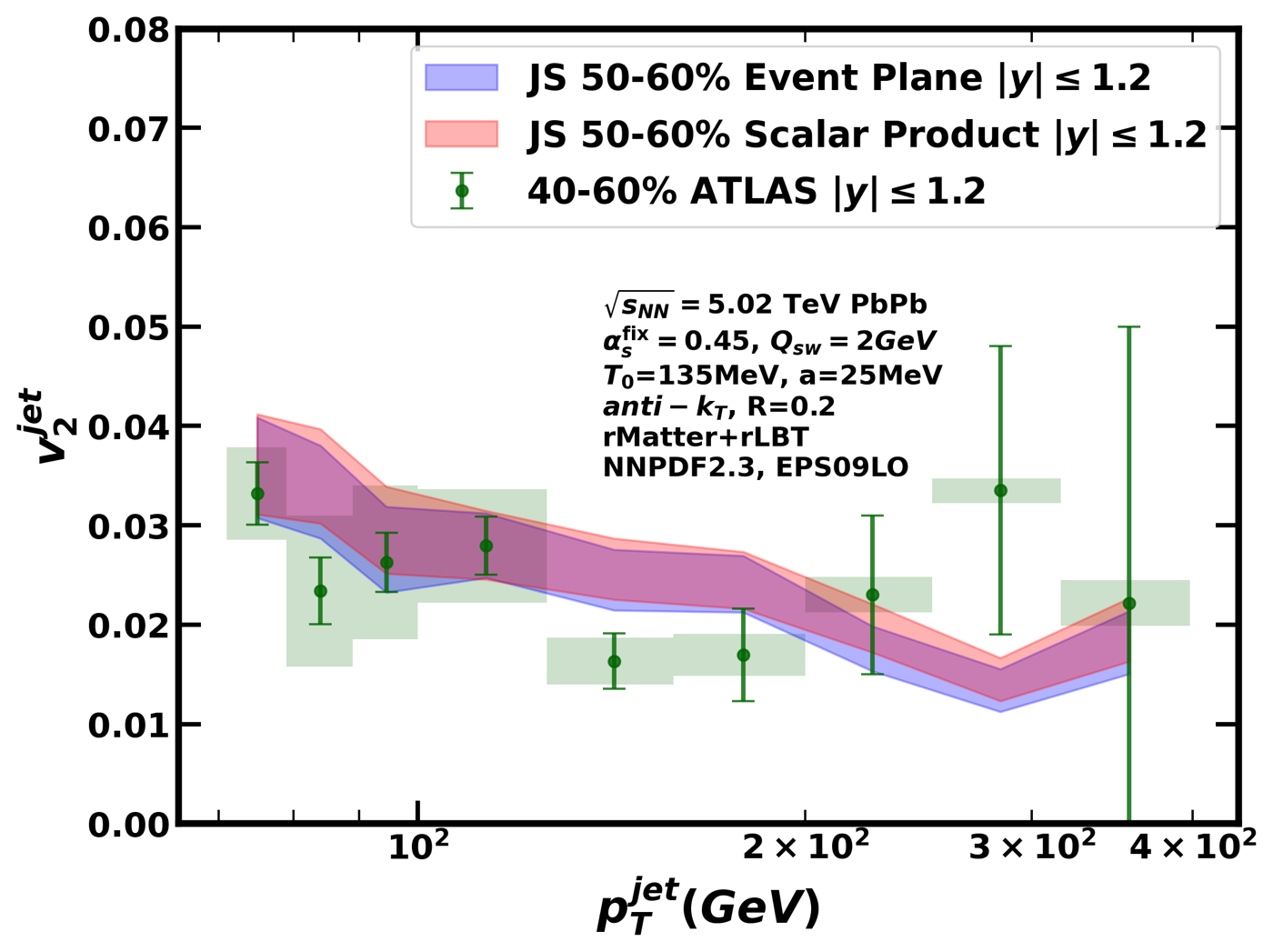}
  \caption{High-$\pT$ $v_2$ of charged hadrons (top) and $R = 0.2$ jets (bottom) for the collisions of
    Fig.~\ref{fig:RAA}: event-plane and scalar-product results (bands) versus
    ATLAS~\cite{ATLAS:2018ezv,ATLAS:2021ktw} and CMS~\cite{CMS:2017xgk} data.}
  \label{fig:v2}
  \vspace{0.3\baselineskip}
  \includegraphics[width=0.32\textwidth]{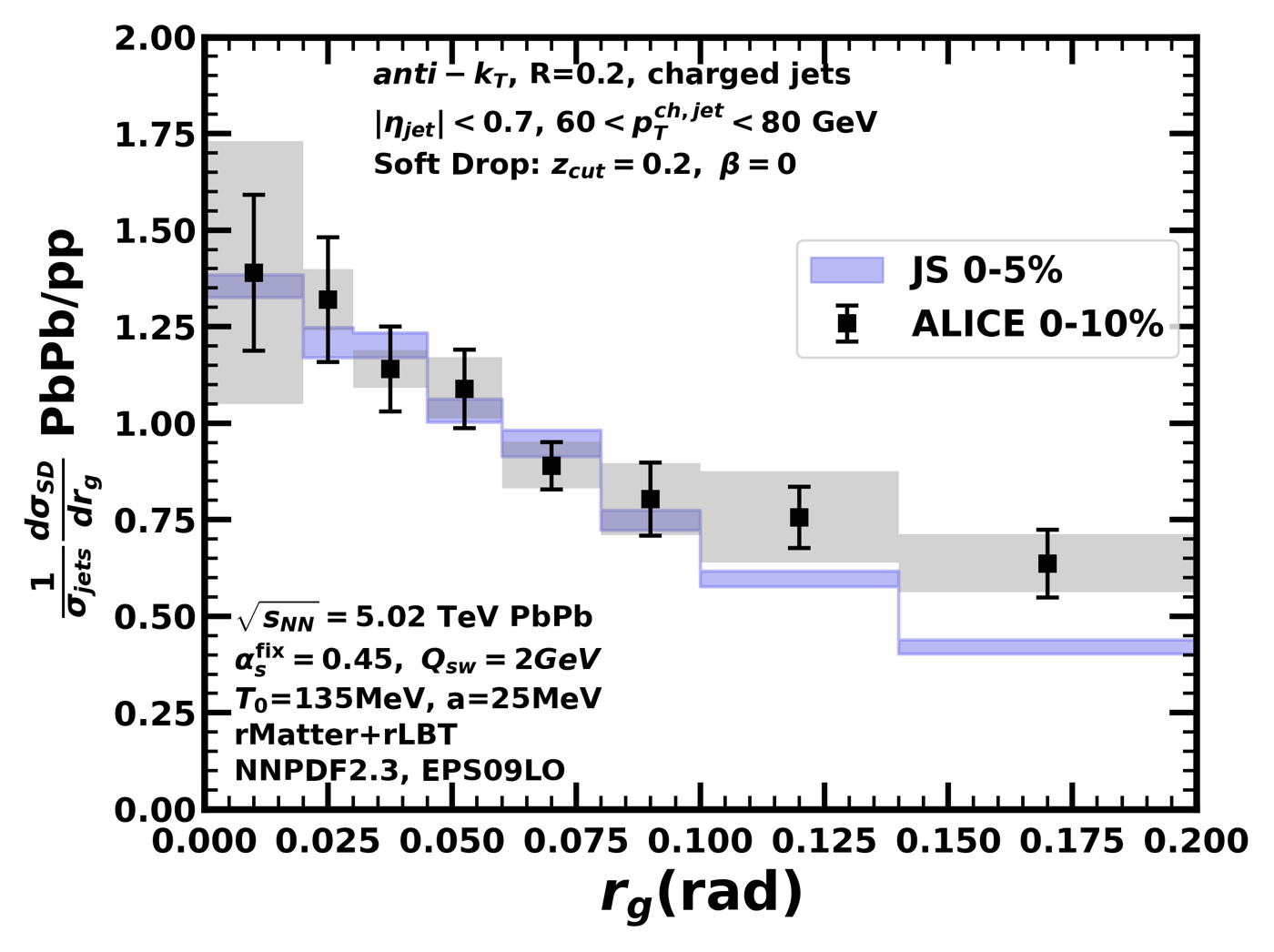}\hspace{0.06\textwidth}
  \includegraphics[width=0.32\textwidth]{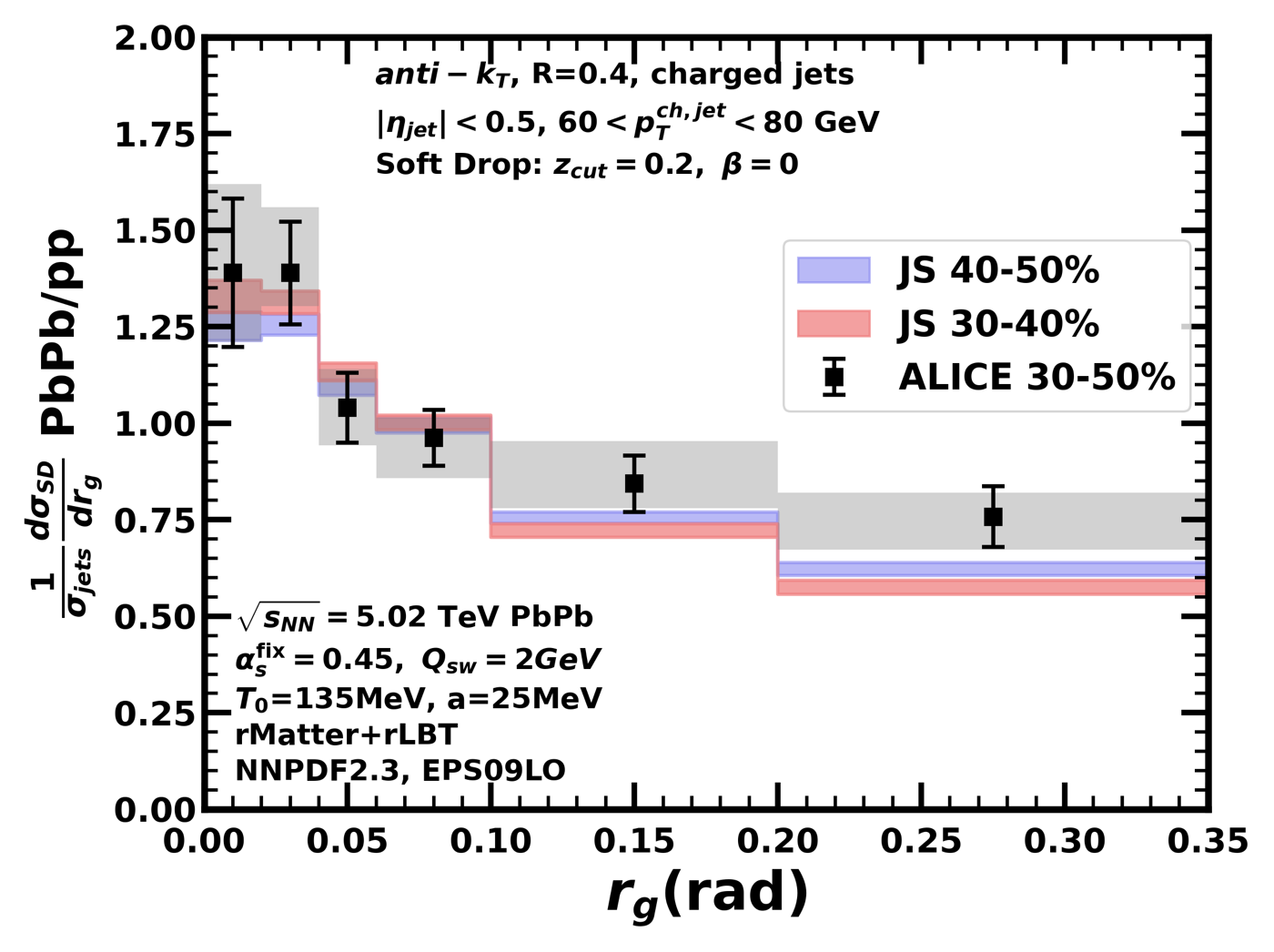}
  \caption{Pb--Pb/$pp$ ratio of the groomed-radius distribution of charged jets with
    $60 < p_{\mathrm{T}}^{\mathrm{ch,jet}} < 80$~GeV in central (left, $R = 0.2$) and semi-peripheral (right,
    $R = 0.4$) collisions, compared with ALICE data~\cite{ALICE:2021obz}.}
  \label{fig:rg}
\end{figure}

For central to semi-peripheral collisions, the model describes the
hadron and jet $\RAA$ well (Fig.~\ref{fig:RAA}). Compared with Ref.~\cite{JETSCAPE:2022jer}, it predicts a
stronger suppression of charged hadrons at $\pT \lesssim 30$~GeV, the region of the jet--hadron tension, in
considerably better agreement with the data. In 50--60\% collisions, the calculation slightly underestimates
the suppression at the low end of the $\pT$ range. This may reflect weaker shadowing in peripheral collisions,
which the impact-parameter-independent EPS09 does not include.

The calculation reproduces the centrality dependence of the measured high-$\pT$ $v_2$ for both hadrons and jets
(Fig.~\ref{fig:v2}), with consistent event-plane and scalar-product results. Shadowing brings the calculated
$v_2$ closer to the data by modifying the hard-parton spectrum and its geometric weighting before final-state
energy loss. Energy loss in the hadronic phase adds to the path-length dependence.

Finally, Fig.~\ref{fig:rg} shows results for the Soft Drop~\cite{Larkoski:2014wba} groomed jet
radius $r_g$, compared with ALICE data~\cite{ALICE:2021obz}.

\section{Conclusions and outlook}
\label{sec:summary}

Modified thermal distributions extend partonic energy loss and recoil into the hot hadronic phase, while
nuclear shadowing accounts for hadronic matter in the initial state. With these changes, the
\matter{}+\lbt{} framework describes charged-hadron and jet $\RAA$ and high-$\pT$ $v_2$ in $5.02$~TeV Pb--Pb
collisions over a wide range of centralities, and is further tested against the groomed jet radius $r_g$. A
Bayesian extraction of the coefficients $a_n$, planned next, will constrain how quickly parton--medium
interactions die out as the medium cools.\label{endofbody}

\clearpage 


\begin{thebibliography}{99}

\bibitem{JETSCAPE:2019udz}
\jetscape{} collaboration, A.~Kumar et al., \emph{JETSCAPE framework: $p+p$ results},
\href{https://doi.org/10.1103/PhysRevC.102.054906}{\emph{Phys. Rev. C} \textbf{102} (2020) 054906}
[\href{https://arxiv.org/abs/1910.05481}{\texttt{1910.05481}}].

\bibitem{Majumder:2013re}
A.~Majumder, \emph{Incorporating space-time within medium-modified jet event generators},
\href{https://doi.org/10.1103/PhysRevC.88.014909}{\emph{Phys. Rev. C} \textbf{88} (2013) 014909}
[\href{https://arxiv.org/abs/1301.5323}{\texttt{1301.5323}}].

\bibitem{Cao:2017qpx}
S.~Cao and A.~Majumder, \emph{Nuclear modification of leading hadrons and jets within a virtuality ordered
parton shower}, \href{https://doi.org/10.1103/PhysRevC.101.024903}{\emph{Phys. Rev. C} \textbf{101} (2020)
024903} [\href{https://arxiv.org/abs/1712.10055}{\texttt{1712.10055}}].

\bibitem{He:2015pra}
Y.~He, T.~Luo, X.-N.~Wang and Y.~Zhu, \emph{Linear Boltzmann transport for jet propagation in the quark-gluon
plasma: elastic processes and medium recoil},
\href{https://doi.org/10.1103/PhysRevC.91.054908}{\emph{Phys. Rev. C} \textbf{91} (2015) 054908}
[Erratum: \href{https://doi.org/10.1103/PhysRevC.97.019902}{\emph{Phys. Rev. C} \textbf{97} (2018) 019902}]
[\href{https://arxiv.org/abs/1503.03313}{\texttt{1503.03313}}].

\bibitem{Cao:2016gvr}
S.~Cao, T.~Luo, G.-Y.~Qin and X.-N.~Wang, \emph{Linearized Boltzmann transport model for jet propagation in the
quark-gluon plasma: heavy quark evolution},
\href{https://doi.org/10.1103/PhysRevC.94.014909}{\emph{Phys. Rev. C} \textbf{94} (2016) 014909}
[\href{https://arxiv.org/abs/1605.06447}{\texttt{1605.06447}}].

\bibitem{JETSCAPE:2022jer}
\jetscape{} collaboration, A.~Kumar et al., \emph{Inclusive jet and hadron suppression in a multistage
approach}, \href{https://doi.org/10.1103/PhysRevC.107.034911}{\emph{Phys. Rev. C} \textbf{107} (2023) 034911}
[\href{https://arxiv.org/abs/2204.01163}{\texttt{2204.01163}}].

\bibitem{JETSCAPE:2024cqe}
\jetscape{} collaboration, R.~Ehlers et al., \emph{Bayesian inference analysis of jet quenching using inclusive
jet and hadron suppression measurements},
\href{https://doi.org/10.1103/PhysRevC.111.054913}{\emph{Phys. Rev. C} \textbf{111} (2025) 054913}
[\href{https://arxiv.org/abs/2408.08247}{\texttt{2408.08247}}].

\bibitem{Park:2019sdn}
\jetscape{} collaboration, C.~Park, \emph{Multi-stage jet evolution through QGP using the JETSCAPE framework:
inclusive jets, correlations and leading hadrons},
\href{https://doi.org/10.22323/1.345.0072}{\emph{PoS} \textbf{HardProbes2018} (2019) 072}
[\href{https://arxiv.org/abs/1902.05934}{\texttt{1902.05934}}].

\bibitem{JETSCAPE:2020hue}
\jetscape{} collaboration, C.~Park et al., \emph{Constraints on jet quenching from a multi-stage energy-loss
approach}, \href{https://doi.org/10.22323/1.387.0150}{\emph{PoS} \textbf{HardProbes2020} (2021) 150}
[\href{https://arxiv.org/abs/2009.02410}{\texttt{2009.02410}}].

\bibitem{Braaten:1989mz}
E.~Braaten and R.D.~Pisarski, \emph{Soft amplitudes in hot gauge theories: a general analysis},
\href{https://doi.org/10.1016/0550-3213(90)90508-B}{\emph{Nucl. Phys. B} \textbf{337} (1990) 569}.

\bibitem{Frenkel:1989br}
J.~Frenkel and J.C.~Taylor, \emph{High temperature limit of thermal QCD},
\href{https://doi.org/10.1016/0550-3213(90)90661-V}{\emph{Nucl. Phys. B} \textbf{334} (1990) 199}.

\bibitem{Kumar:2020wvb}
A.~Kumar, A.~Majumder and J.H.~Weber, \emph{Jet transport coefficient $\hat{q}$ in lattice QCD},
\href{https://doi.org/10.1103/PhysRevD.106.034505}{\emph{Phys. Rev. D} \textbf{106} (2022) 034505}
[\href{https://arxiv.org/abs/2010.14463}{\texttt{2010.14463}}].

\bibitem{Datta:2025hmp}
R.~Datta and A.~Majumder, \emph{The effect of hadronic matter on parton energy loss},
\href{https://arxiv.org/abs/2512.23692}{\texttt{arXiv:2512.23692 [hep-ph]}}.

\bibitem{Eskola:2009uj}
K.J.~Eskola, H.~Paukkunen and C.A.~Salgado, \emph{EPS09: a new generation of NLO and LO nuclear parton
distribution functions}, \href{https://doi.org/10.1088/1126-6708/2009/04/065}{\emph{JHEP} \textbf{04} (2009)
065} [\href{https://arxiv.org/abs/0902.4154}{\texttt{0902.4154}}].

\bibitem{Moreland:2014oya}
J.S.~Moreland, J.E.~Bernhard and S.A.~Bass, \emph{Alternative ansatz to wounded nucleon and binary collision
scaling in high-energy nuclear collisions},
\href{https://doi.org/10.1103/PhysRevC.92.011901}{\emph{Phys. Rev. C} \textbf{92} (2015) 011901}
[\href{https://arxiv.org/abs/1412.4708}{\texttt{1412.4708}}].

\bibitem{Liu:2015nwa}
J.~Liu, C.~Shen and U.~Heinz, \emph{Pre-equilibrium evolution effects on heavy-ion collision observables},
\href{https://doi.org/10.1103/PhysRevC.91.064906}{\emph{Phys. Rev. C} \textbf{91} (2015) 064906}
[\href{https://arxiv.org/abs/1504.02160}{\texttt{1504.02160}}].

\bibitem{Schenke:2010nt}
B.~Schenke, S.~Jeon and C.~Gale, \emph{(3+1)D hydrodynamic simulation of relativistic heavy-ion collisions},
\href{https://doi.org/10.1103/PhysRevC.82.014903}{\emph{Phys. Rev. C} \textbf{82} (2010) 014903}
[\href{https://arxiv.org/abs/1004.1408}{\texttt{1004.1408}}].

\bibitem{Paquet:2015lta}
J.-F.~Paquet, C.~Shen, G.S.~Denicol, M.~Luzum, B.~Schenke, S.~Jeon and C.~Gale, \emph{Production of photons
in relativistic heavy-ion collisions},
\href{https://doi.org/10.1103/PhysRevC.93.044906}{\emph{Phys. Rev. C} \textbf{93} (2016) 044906}
[\href{https://arxiv.org/abs/1509.06738}{\texttt{1509.06738}}].

\bibitem{Sjostrand:2007gs}
T.~Sj\"ostrand, S.~Mrenna and P.Z.~Skands, \emph{A brief introduction to PYTHIA 8.1},
\href{https://doi.org/10.1016/j.cpc.2008.01.036}{\emph{Comput. Phys. Commun.} \textbf{178} (2008) 852}
[\href{https://arxiv.org/abs/0710.3820}{\texttt{0710.3820}}].

\bibitem{NNPDF:2012ball}
NNPDF collaboration, R.D.~Ball et al., \emph{Parton distributions with LHC data},
\href{https://doi.org/10.1016/j.nuclphysb.2012.10.003}{\emph{Nucl. Phys. B} \textbf{867} (2013) 244}
[\href{https://arxiv.org/abs/1207.1303}{\texttt{1207.1303}}].

\bibitem{CMS:2016xef}
CMS collaboration, V.~Khachatryan et al., \emph{Charged-particle nuclear modification factors in PbPb and pPb
collisions at $\sqrt{s_{\mathrm{NN}}} = 5.02$~TeV},
\href{https://doi.org/10.1007/JHEP04(2017)039}{\emph{JHEP} \textbf{04} (2017) 039}
[\href{https://arxiv.org/abs/1611.01664}{\texttt{1611.01664}}].

\bibitem{ATLAS:2014cpa}
ATLAS collaboration, G.~Aad et al., \emph{Centrality and rapidity dependence of inclusive jet production in
$\sqrt{s_{\mathrm{NN}}} = 5.02$~TeV proton-lead collisions with the ATLAS detector},
\href{https://doi.org/10.1016/j.physletb.2015.07.023}{\emph{Phys. Lett. B} \textbf{748} (2015) 392}
[\href{https://arxiv.org/abs/1412.4092}{\texttt{1412.4092}}].

\bibitem{ATLAS:2022kqu}
ATLAS collaboration, G.~Aad et al., \emph{Charged-hadron production in $pp$, $p$+Pb, Pb+Pb, and Xe+Xe
collisions at $\sqrt{s_{\mathrm{NN}}} = 5$~TeV with the ATLAS detector at the LHC},
\href{https://doi.org/10.1007/JHEP07(2023)074}{\emph{JHEP} \textbf{07} (2023) 074}
[\href{https://arxiv.org/abs/2211.15257}{\texttt{2211.15257}}].

\bibitem{ATLAS:2018gwx}
ATLAS collaboration, M.~Aaboud et al., \emph{Measurement of the nuclear modification factor for inclusive jets
in Pb+Pb collisions at $\sqrt{s_{\mathrm{NN}}} = 5.02$~TeV with the ATLAS detector},
\href{https://doi.org/10.1016/j.physletb.2018.10.076}{\emph{Phys. Lett. B} \textbf{790} (2019) 108}
[\href{https://arxiv.org/abs/1805.05635}{\texttt{1805.05635}}].

\bibitem{CMS:2021vui}
CMS collaboration, A.M.~Sirunyan et al., \emph{First measurement of large area jet transverse momentum spectra
in heavy-ion collisions}, \href{https://doi.org/10.1007/JHEP05(2021)284}{\emph{JHEP} \textbf{05} (2021) 284}
[\href{https://arxiv.org/abs/2102.13080}{\texttt{2102.13080}}].

\bibitem{ATLAS:2018ezv}
ATLAS collaboration, M.~Aaboud et al., \emph{Measurement of the azimuthal anisotropy of charged particles
produced in $\sqrt{s_{\mathrm{NN}}} = 5.02$~TeV Pb+Pb collisions with the ATLAS detector},
\href{https://doi.org/10.1140/epjc/s10052-018-6468-7}{\emph{Eur. Phys. J. C} \textbf{78} (2018) 997}
[\href{https://arxiv.org/abs/1808.03951}{\texttt{1808.03951}}].

\bibitem{ATLAS:2021ktw}
ATLAS collaboration, G.~Aad et al., \emph{Measurements of azimuthal anisotropies of jet production in Pb+Pb
collisions at $\sqrt{s_{\mathrm{NN}}} = 5.02$~TeV with the ATLAS detector},
\href{https://doi.org/10.1103/PhysRevC.105.064903}{\emph{Phys. Rev. C} \textbf{105} (2022) 064903}
[\href{https://arxiv.org/abs/2111.06606}{\texttt{2111.06606}}].

\bibitem{CMS:2017xgk}
CMS collaboration, A.M.~Sirunyan et al., \emph{Azimuthal anisotropy of charged particles with transverse
momentum up to 100~GeV/$c$ in PbPb collisions at $\sqrt{s_{\mathrm{NN}}} = 5.02$~TeV},
\href{https://doi.org/10.1016/j.physletb.2017.11.041}{\emph{Phys. Lett. B} \textbf{776} (2018) 195}
[\href{https://arxiv.org/abs/1702.00630}{\texttt{1702.00630}}].

\bibitem{ALICE:2021obz}
ALICE collaboration, S.~Acharya et al., \emph{Measurement of the groomed jet radius and momentum splitting
fraction in pp and Pb--Pb collisions at $\sqrt{s_{\mathrm{NN}}} = 5.02$~TeV},
\href{https://doi.org/10.1103/PhysRevLett.128.102001}{\emph{Phys. Rev. Lett.} \textbf{128} (2022) 102001}
[\href{https://arxiv.org/abs/2107.12984}{\texttt{2107.12984}}].

\bibitem{Larkoski:2014wba}
A.J.~Larkoski, S.~Marzani, G.~Soyez and J.~Thaler, \emph{Soft drop},
\href{https://doi.org/10.1007/JHEP05(2014)146}{\emph{JHEP} \textbf{05} (2014) 146}
[\href{https://arxiv.org/abs/1402.2657}{\texttt{1402.2657}}].

\bibitem{jetmod}
\jetscape{} framework, \texttt{jetmod} branch, \url{https://github.com/JETSCAPE/JETSCAPE/tree/jetmod}.

\end{thebibliography}
\end{document}